\documentclass[11pt,a4paper]{article}
\usepackage[margin=2.4cm]{geometry}
\usepackage{amsmath,amssymb}
\usepackage{mathptmx}
\usepackage{graphicx}
\usepackage{cite}
\usepackage{algorithm}
\usepackage{algorithmic}
\usepackage{tikz}
\usepackage{xcolor}
\usepackage{booktabs}
\usepackage{indentfirst}
\usepackage[hidelinks]{hyperref}
\graphicspath{{figures_update/}}
\makeatletter
\renewenvironment{thebibliography}[1]
     {\section*{\refname}%
      \list{\@biblabel{\@arabic\c@enumiv}}%
           {\settowidth\labelwidth{\@biblabel{#1}}%
            \addtolength\labelwidth{1.6em}%
            \leftmargin\labelwidth
            \advance\leftmargin\labelsep
            \itemindent\z@
            \parsep\z@ \@plus\p@
            \usecounter{enumiv}%
            \let\p@enumiv\@empty
            \renewcommand\theenumiv{\@arabic\c@enumiv}}%
      \sloppy
      \clubpenalty4000
      \@clubpenalty \clubpenalty
      \widowpenalty4000%
      \sfcode`\.\@m}
     {\def\@noitemerr
       {\@latex@warning{Empty `thebibliography' environment}}%
      \endlist}
\makeatother

\algsetup{indent=1em,linenodelimiter=:}

\title{Contrastive Motif Co-membership Regularized Symmetric Nonnegative Matrix Factorization for Community Detection}

\author{%
Zhiyang Zhang\\
\small School of Computer Science and Technology, Dongguan University of Technology\\
\small Dongguan, China\\
\small\texttt{261115048@dgut.edu.cn}\\[10pt]
Wanghui Xiao\\
\small Education Information Technology Center\\
\small Southwest University of Political Science and Law, Chongqing, China\\
\small\texttt{xiaowanghui007@126.com}\\[10pt]
Zhigang Liu$^{\ast}$\\
\small School of Computer Science and Technology, Dongguan University of Technology\\
\small Dongguan, China\\
\small\texttt{liuzhigang@dgut.edu.cn}\\[4pt]
\small $^{\ast}$Corresponding author.
}
\date{}

\begin{document}
\maketitle

\begin{abstract}
Most community detectors that exploit network motifs begin by projecting higher-order structures onto pairwise matrices. The projection makes the computation manageable, but it hides the event that matters: whether all nodes of a motif select one community together. We address this event with contrastive motif co-membership regularized symmetric nonnegative matrix factorization (C-MCR-SNMF). A motif of arbitrary order is summarized by a continuous co-membership score, which coincides with the all-in-one indicator for hard assignments and remains bounded for soft ones. Rather than projecting a motif onto pairs, the model rewards joint community agreement on observed instances and penalizes identical agreement on structurally matched non-instances. The contrast is combined with adjacency reconstruction, graph smoothness and a data-adaptive community-size penalty inside a row-simplex feasible region. We derive the full gradient and solve the model by projected gradient with coefficient calibration and backtracking. Experiments on six benchmark networks show that C-MCR-SNMF delivers the best mean NMI and AC on five of them, with average improvements of 4.47 and 4.91 percentage points over the strongest baselines.
\end{abstract}

\section{Introduction}
\label{sec:intro}

Complex networks offer a common language for interacting systems in social, biological, information and technological domains. Their vertices are frequently organized into communities, that is, groups whose internal connections are much denser than the connections that run between groups \cite{girvan2002,fortunato2016}. Recovering this mesoscopic organization is a central task of network analysis, and it remains difficult because empirical networks are sparse, noisy and strongly heterogeneous \cite{jin2023,su2024,li2024}. A large family of algorithms works with edges or with pairwise similarity values, even though many communities are shaped by interactions that tie together three or more nodes at once.

The network viewpoint is productive well outside its traditional territory as well. Clustering and embedding pipelines have been designed for attributed, heterogeneous and web-scale graphs \cite{cheng2022a,hu2022a,hu2023fcanmopso,yang2025linkbased,hu2020an,zhou2023cryptocurr}, and graph representations of time series, such as visibility graphs, turn sequential observations into topological features that support forecasting and decision analysis \cite{mao2019ts,mao2019cci,mao2021ccip,mao2023simvgnet,mao2023avgnets,mao2023cikm}. In all these cases the usefulness of the representation depends on which relational patterns the model is allowed to see.

Nonnegative matrix factorization (NMF) is a natural engine for community detection: it produces additive memberships that are easy to interpret \cite{lee1999} and is tightly related to spectral clustering \cite{ding2005}. Early community-oriented designs factorize the adjacency matrix itself \cite{wang2011}, tie the two factors together for undirected similarity data \cite{kuang2012}, or add graph regularization so that connected vertices receive similar codes \cite{cai2011}. Later studies introduced homophily-aware constraints \cite{ye2020}, systematically reviewed the role of regularizers \cite{he2022}, and handled high-order proximity \cite{liu2023}, graph bi-regularization \cite{liu2024}, deep asymmetry \cite{hajiveiseh2024}, relaxed symmetry \cite{liu2025} and tri-factorization \cite{sohrabi2026gr}. Symmetric NMF (SNMF) is especially suitable for undirected graphs, and a dedicated line of work has studied its accuracy, convergence and variants for undirected networks \cite{luo2022snmf,luo2021highlyaccu,liu2022symmetry,liu2023constraint,wang2022multiconst,liu2021convergenc,song2020symmetric,li2022symmetric,li2023secondorder,luo2023admm}. What these models share is that the structural evidence is still summarized by an $n\times n$ matrix; the objective therefore remains pairwise no matter how much multi-hop or higher-order information is folded in.

Higher-order analysis supplies the complementary perspective. Network motifs are small subgraphs that occur far more often than expected \cite{milo2002}, and motif-based spectral clustering exposes organization that edge-based methods overlook \cite{benson2016}. Hypergraphs model multiway relations natively \cite{zhou2006}, and hypergraph modularity supports generative community inference \cite{chodrow2021,yu2024}. Motif-aware propagation \cite{wu2023} and motif-based modularity maximization \cite{xiao2025} follow the same philosophy. More recent contributions include neighborhood differentiation \cite{hu2025}, deep structural entropy \cite{zhang2025}, mix-order motif factorization \cite{bu2025}, deep motif-regularized factorization \cite{sohrabi2026dmra} and attribute-augmented neural community search \cite{lin2026ncsac}. Still, most motif-aware detectors project every $q$-node instance onto pairwise weights; a triangle, for instance, becomes three weighted edges.

Such a projection is computationally convenient, but it discards exactly the information that separates a motif from a bundle of edges, namely whether all $q$ participants jointly choose one community. After projection, a cohesive triangle and three moderately strong pairs can look alike. A purely attractive motif term is also easy to mislead: an open wedge with two strong edges would be rewarded as if the missing edge existed, and because the reward grows with agreement, the optimizer may concentrate many nodes into a few communities. Three properties are therefore desirable: a score defined on the whole motif rather than on pairs, a contrast between genuine instances and structurally matched non-instances, and a safeguard against degenerate concentration.

The present work introduces C-MCR-SNMF (contrastive motif co-membership regularized SNMF). For a $q$-node structure, the motif co-membership score adds, over communities, the product of the membership coordinates of the participating nodes. For hard assignments the score equals one exactly when all nodes choose the same community; for soft assignments it lies in $[0,1]$ and gives a bounded relaxation. The model rewards this score on observed motifs, suppresses it on matched non-instances, and couples the contrast with adjacency reconstruction, graph smoothness and a data-adaptive community-size penalty under row-simplex constraints. Closed triangles act as positives in the experiments, while open wedges and degree-matched non-triangles act as negatives. Because the motif gradient is signed and the feasible set is a product of simplexes, the model is optimized by projected gradient with backtracking.

The main contributions are threefold.
\begin{itemize}
\item We define a motif co-membership score for a general $q$-node structure and build a contrastive regularizer that separates complete motif instances from matched non-instances without any pairwise projection.
\item We formulate C-MCR-SNMF, which couples reconstruction, graph smoothness, direct motif agreement and data-adaptive community-size control in one interpretable simplex-constrained objective.
\item We derive the full gradient and an efficient projected-gradient algorithm with coefficient calibration and exact simplex projection, together with a sparse motif-message accumulation scheme that avoids an $n^q$ tensor.
\end{itemize}

Section~\ref{sec:related} reviews related work, Section~\ref{sec:prelim} introduces notation and the baseline model, Section~\ref{sec:method} presents C-MCR-SNMF, Section~\ref{sec:opt} develops the optimization and complexity analysis, Section~\ref{sec:exp} reports experiments, and Section~\ref{sec:conclusion} concludes the paper.

\section{Related Work}
\label{sec:related}

\subsection{Matrix Factorization for Community Detection}
Nonnegative factorization of the adjacency matrix was among the first interpretable formulations of community detection \cite{wang2011}, and symmetric variants that share one factor across both directions of an undirected graph soon followed \cite{kuang2012}. Graph-regularized NMF added a Laplacian penalty that enforces piecewise-smooth codes over the observed topology \cite{cai2011}, an idea that has been refined from several angles: homophily preservation \cite{ye2020}, constraint design \cite{liu2024,liu2025}, high-order proximity modeling \cite{liu2023}, deep asymmetric encoders \cite{hajiveiseh2024} and tri-factorized models \cite{sohrabi2026gr}, to name a few. Surveys of this family are available in \cite{he2022}. A parallel and more recent stream focuses on symmetric factorizations tailored to undirected networks, where a single factor $H$ satisfies $A\approx HH^\top$; studies along this stream have examined mutual-information-inspired regularization \cite{luo2021highlyaccu}, symmetry and nonnegativity constraints \cite{liu2022symmetry}, constraint-induced penalties \cite{liu2023constraint}, multi-constrained embeddings \cite{wang2022multiconst}, convergence of multiplicative updates \cite{liu2021convergenc}, triple-factorization-based and triple-factorization-like symmetric models \cite{song2020symmetric,li2022symmetric}, second-order symmetric models \cite{li2023secondorder}, alternating-direction solvers \cite{luo2023admm} and systematic analyses of symmetric NMF-based detectors \cite{luo2022snmf}. These approaches differ in constraints, regularizers and solvers, yet all of them consume an $n\times n$ matrix. Even when a high-order proximity matrix is constructed explicitly \cite{liu2023}, the group event is pre-aggregated into edge weights before the objective is written, so the $q$-ary nature of the event is no longer visible to the optimizer.

\subsection{Latent Factor Analysis for Incomplete and Sparse Data}
A closely related body of work models high-dimensional and incomplete matrices by latent factor analysis (LFA), where the observed entries are approximated by low-rank inner products and the missing entries are predicted by the learned factors. Research on LFA has advanced along several lines: instance-frequency-weighted regularization \cite{luo2021an}, $\beta$-divergence losses \cite{luo2021nonnegativ}, extended stochastic gradient solvers \cite{luo2021latent}, unconstrained factorizations \cite{luo2021algorithms}, $\ell_1$/$\ell_2$-oriented norms \cite{wu2022an}, robust losses \cite{wu2021robust}, multi-metric criteria \cite{wu2024mmlf}, posterior-neighborhood regularization \cite{wu2022a}, data-characteristic-aware models \cite{wu2020a} and latent-factor-based online feature selection \cite{wu2022ax}. A second line enlarges the model capacity: deep and multilayer latent factor models \cite{wu2021a,wu2024a}, double-space and double-norm ensembles \cite{wu2023a}, outlier-resilient and debiasing autoencoders \cite{wu2025an,bi2024a,huang2024a}, hyperparameter learning for deep recommenders \cite{wu2023hyperparam}, graph-incorporated LFA \cite{wu2023ax}, spatiotemporal low-rank recovery \cite{wu2025robust}, temporal pattern-aware models \cite{luo2020temporal} and evolution-optimized network embedding \cite{xu2022a}. These studies demonstrate how expressive factorization regularizers can be, and several of them already use graph or neighborhood information \cite{wu2023ax,wu2022a}. Their target, however, is matrix or tensor completion rather than community detection, and the graph structure they exploit is pairwise; none of them contrasts a motif against a matched non-instance.

\subsection{Training Algorithms for Nonconvex Factorization}
Because factorization models are nonconvex, the optimizer often determines accuracy as much as the objective does. Swarm-intelligence methods form one family: position-transitional particle swarm optimization \cite{luo2022positiontr}, differential-evolution-enhanced variants \cite{chen2023a}, pseudo-gradient-adjusted PSO \cite{luo2024pseudo}, state-migration PSO \cite{chen2024ax} and dynamic stochastic reorientation PSO \cite{lyu2026dynamic}. Control-theoretic ideas form another: nonlinear and fuzzy PID controllers adjust the learning dynamics of stochastic gradient descent \cite{li2024a,yuan2024a,li2025learning}, proportional-integral controllers enhance nonnegative LFA \cite{yuan2025a}, adaptive PID terms are attached to nonnegative latent factor analysis \cite{li2026adaptivepid}, and Kalman filtering tracks temporally evolving factors \cite{yuan2023a}. Divergence-generalized criteria \cite{shang2022an,yuan2024adaptive}, genetic two-step optimization \cite{lyu2026genetic}, momentum-accelerated parallel stochastic gradient descent \cite{luo2021efficient}, generalized Nesterov acceleration \cite{luo2022generalize}, asynchronous parallel fuzzy updates \cite{qin2024asynchrono}, fast nonnegative solvers \cite{luo2023fast} and multilayered randomized models \cite{yuan2022a} complete the picture. These studies show that constraint handling and step control deserve explicit design. In our setting the motif term contributes signed gradients while the constraints are simplexes; plain multiplicative updates are therefore inapplicable, which motivates the projected-gradient scheme of Section~\ref{sec:opt}.

\subsection{Graph Neural Networks and Graph Representation Learning}
Graph neural networks (GNNs) learn node representations by aggregating information from neighborhoods, and they have become the default tool for representation learning on graphs. Recent architectures emphasize symmetry preservation through dual streams \cite{chen2024sdgnn}, efficient $k$-hop neighborhood aggregation \cite{chen2025enhancing}, tensor alliance attention \cite{wang2025gtat}, graph tensor convolution \cite{wang2026graph}, high-order convolution with assorted time-frequency transforms \cite{wang2026advanced} and dual-channel propagation guided by personalized PageRank \cite{lin2026dual}. Related designs couple GNN encoders with latent feature analysis \cite{bi2023twostream}, incorporate latent factorization of tensors into spatiotemporal graph networks \cite{luo2026spatiotemp}, inject node collaboration into message passing \cite{yuan2025nodecollaboration} or resonate neighborhoods adaptively \cite{chen2025neighborhood}. These models are powerful, but they usually optimize node-level or link-level objectives and rely on learned aggregation; they do not explicitly score whether the nodes of a given motif share a label, and adding such a score as a plug-in regularizer is non-trivial when aggregation is nonlinear.

\subsection{Tensor Factorization and Dynamic Network Representation}
Tensors extend matrices to three or more modes, and therefore describe multi-way dependence that pairwise models cannot express. Latent factorization of tensors has been used to represent large-scale dynamically weighted directed networks \cite{luo2022a}, with diversified regularization \cite{wu2022advancing}, PID-controlled learning \cite{wu2022axx}, fine-grained regularization \cite{wu2024ax}, convolution biases \cite{wang2025a}, temporal relation awareness \cite{wu2026temporal} and fuzzy Nesterov acceleration \cite{wu2026a}. Nonlinear canonical polyadic decomposition \cite{luo2022neulft}, neural and auto-encoding Tucker decompositions \cite{tang2025neural,tang2025autoencodi}, biased non-negative Tucker factorization \cite{tang2024temporal}, block term decompositions \cite{wang2025biased}, tensor wheel decompositions \cite{chen2025an}, tensor ring factorization \cite{wang2026a}, hyperbolic embeddings \cite{wu2026latent}, proximal ADMM solvers \cite{liao2025a}, tensor causal convolution \cite{liao2025ax}, generalized Nesterov acceleration \cite{chen2024a} and adaptively bias-extended models \cite{xu2025an} further broaden the family. Tensor methods have also been applied to traffic data imputation and prediction \cite{xu2023hrstlr,yang2025latent,lin2025a}. While tensors capture multi-way dependence along modes such as node, time and context, a motif instance is a specific $q$-node subgraph rather than a mode slice. The two views are complementary: tensor models exploit global multi-way structure, whereas our regularizer scores individual higher-order instances. We therefore treat tensor techniques as an orthogonal extension.

\subsection{Motif-Aware and Hypergraph Community Detection}
Motif analysis originated in the study of subgraph frequencies in biological and social networks \cite{milo2002}. Benson et al.\ showed that motif adjacency matrices, together with spectral clustering, reveal organization invisible to edge-based methods \cite{benson2016}. Hypergraph models represent multiway relations directly \cite{zhou2006}, and hypergraph modularity has been connected to generative block models \cite{chodrow2021,yu2024}. Within the factorization family, motif information has been injected through motif-aware feature propagation \cite{wu2023}, motif-based modularity optimization \cite{xiao2025} and mix-order motif factorization \cite{bu2025}, while deep motif-regularized asymmetric NMF couples motif regularization with a multilayer architecture \cite{sohrabi2026dmra}. Graph clustering has also benefited from neighborhood differentiation \cite{hu2025}, structural entropy \cite{zhang2025} and neural community search \cite{lin2026ncsac}. These methods confirm the value of higher-order signals, but their motif terms are either projections onto pairs or attraction-only penalties without structural controls. None of them contrasts an observed motif with a degree-matched non-instance inside the membership space.

\subsection{Summary of the Gap}
Three observations follow from the above review. First, motif information is almost always compressed into pairwise weights before an objective is defined, so the all-in-one-community event is never tested. Second, existing motif regularizers are attractive only, and therefore cannot distinguish a complete instance from a wedge whose missing edge is absent. Third, agreement-based rewards can concentrate mass in a few communities, and current models rarely include an explicit size-control mechanism. C-MCR-SNMF is designed to address all three points simultaneously.

\section{Preliminaries}
\label{sec:prelim}

\subsection{Problem Statement}

\textit{Network.} A network $G=(V,E,A)$ is assumed to be simple, undirected and unweighted, with vertex set $V=\{v_1,\ldots,v_n\}$, edge set $E$, and symmetric adjacency $A\in\{0,1\}^{n\times n}$ whose diagonal is zero. The degree of node $i$ is $d_i=\sum_j a_{ij}$, and $D=\operatorname{diag}(d_1,\ldots,d_n)$ collects all degrees.

\textit{Motif.} A motif $\mathcal M$ of order $q$ is a prescribed connectivity pattern; an instance is a $q$-tuple of nodes whose induced subgraph agrees with $\mathcal M$ \cite{milo2002}, and the set of instances observed in $G$ is written $\mathcal S_{\mathcal M}^{+}$. Such patterns describe joint interactions that cannot be recovered from edges taken in isolation \cite{benson2016}. The framework below accepts any $q$, and triangles ($q=3$) are examined in the experiments.

A common treatment is to accumulate node co-occurrences into a motif adjacency matrix. Spectral and Laplacian tools then apply without modification, yet every $q$-node instance is collapsed into pairwise weights. In contrast, the regularizer studied here acts on the joint event that all participants choose one community, which is what separates it from a quadratic penalty built on a motif Laplacian.

\textit{Community structure.} A nonoverlapping $K$-community structure of $G$ is a partition $\mathcal C=\{C_1,\ldots,C_K\}$ of $V$ into nonempty disjoint sets such that connections inside a set are stronger than those leaving it \cite{fortunato2016,lin2026ncsac}. Given $G$, $K$ and the extracted motifs, the goal is to estimate $H\in\mathbb R_+^{n\times K}$ and labels $z_i\in\{1,\ldots,K\}$ in an unsupervised manner. The estimate should reproduce connectivity, be locally smooth, separate motifs from similar non-instances, and avoid collapse.

\subsection{Graph-Regularized NMF for Community Detection}

NMF represents a nonnegative matrix as the product of two low-rank nonnegative factors \cite{lee1999,li2026adaptivepid}, typically by solving
\begin{equation}
\min_{U,V\geq 0}\ \frac{1}{2}\left\|A-UV^\top\right\|_F^2,
\label{eq:nmf}
\end{equation}
Here the rows of $U$ and $V$, both in $\mathbb R_+^{n\times K}$, are interpreted as latent memberships of the $n$ items in $K$ groups. This two-factor parameterization is invariant to rescaling, and $U$ and $V$ need not describe the same geometry even for a symmetric input. For nonoverlapping communities, the two factors should therefore be tied together.

For a symmetric $A$, symmetric NMF (SNMF) keeps a single factor \cite{kuang2012,luo2022snmf} and solves
\begin{equation}
\min_{H\geq 0}\ \frac{1}{4}\left\|A-HH^\top\right\|_F^2.
\label{eq:snmf}
\end{equation}
With the coefficient $1/4$, the gradient takes the compact form $H(H^\top H)-AH$, and hard labels follow from row-wise argmax, $z_i=\arg\max_c h_{ic}$. Under this factorization, $h_i^\top h_j$ serves as an affinity estimate between nodes $i$ and $j$ \cite{yuan2025nodecollaboration}, while $h_{ic}$ indicates how strongly node $i$ belongs to community $c$. SNMF thus ties reconstruction to clustering, yet it offers no way to tell whether an affinity reflects a local neighborhood or a higher-order motif.

Graph regularization is a standard remedy: neighboring vertices are pushed toward similar codes \cite{cai2011,chen2025neighborhood}. Writing $L=D-A$ for the combinatorial Laplacian, graph-regularized SNMF reads
\begin{equation}
\min_{H\geq 0}\ \frac{1}{4}\left\|A-HH^\top\right\|_F^2
+\frac{\lambda}{2}\operatorname{Tr}(H^\top L H).
\label{eq:grsnmf}
\end{equation}
Neither term looks beyond pairs of nodes, which is why a regularizer over the joint memberships of an entire motif is needed.

\section{Proposed Method}
\label{sec:method}

C-MCR-SNMF augments graph-regularized SNMF with a joint motif agreement term. Triangles are used below to illustrate the formulation.

\subsection{Motif Co-membership Representation}

Each row of $H$ is restricted to the probability simplex. This removes the scale ambiguity and admits a probabilistic reading. The feasible set is
\begin{equation}
\mathcal F=\left\{H\in\mathbb R_+^{n\times K}:H\mathbf 1_K=\mathbf 1_n\right\}.
\label{eq:feasible}
\end{equation}

\subsubsection{Positive and Negative Motif Structures}

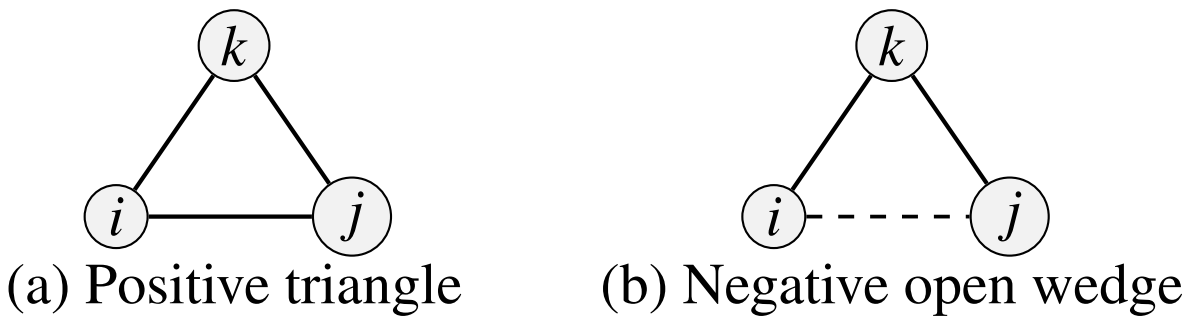
\begin{figure}[htbp]
\centering
\begin{tikzpicture}[x=0.78cm,y=0.78cm,
node/.style={circle,draw=black,fill=black!5,inner sep=1.5pt},
edge/.style={draw=black,line width=0.8pt}]
  \begin{scope}[xshift=0cm]
    \node[node] (a1) at (0,0) {$i$};
    \node[node] (a2) at (2,0) {$j$};
    \node[node] (a3) at (1,1.45) {$k$};
    \draw[edge] (a1)--(a2)--(a3)--(a1);
    \node[black] at (1,-0.62) {(a) Positive triangle};
  \end{scope}
  \begin{scope}[xshift=4.35cm]
    \node[node] (b1) at (0,0) {$i$};
    \node[node] (b2) at (2,0) {$j$};
    \node[node] (b3) at (1,1.45) {$k$};
    \draw[edge] (b1)--(b3)--(b2);
    \draw[black,dashed,line width=0.7pt] (b1)--(b2);
    \node[black] at (1,-0.62) {(b) Negative open wedge};
  \end{scope}
\end{tikzpicture}
\caption{A triangle-based example of positive and negative motif structures. The dashed edge is absent from the observed network.}
\label{fig:triads}
\end{figure}

Let $\mathcal S^{+}$ hold observed motifs and $\mathcal S^{-}$ hold similar non-instances. When $\mathcal M$ is a triangle, the positives are closed triangles, and the negatives mix open wedges with degree-matched non-triangles; Fig.~\ref{fig:triads} depicts both. Because the indices obey $i<j<k$, each triple is counted once and its nodes are distinct:
\begin{equation}
\mathcal T^+=\{(i,j,k):i<j<k,\ a_{ij}a_{ik}a_{jk}=1\},\qquad
\mathcal T_{\mathrm{w}}^-=\{(i,j,k):i<j<k,\ a_{ij}+a_{ik}+a_{jk}=2\}.
\label{eq:triad-sets}
\end{equation}
For open wedges, centers are drawn with probability proportional to the number of neighbor pairs they admit, after which one pair is chosen uniformly. A degree-matched proposal starts from a uniformly drawn retained triangle, and each of its nodes is replaced by a uniformly drawn node from the same degree bin. Candidates that repeat a node, form a closed triangle or duplicate an existing unordered triple are discarded.

\subsubsection{Motif Co-membership}

Given a $q$-node structure $\tau=(v_{i_1},\ldots,v_{i_q})$ of distinct nodes, the co-membership of $\tau$ under $H\in\mathcal F$ is
\begin{equation}
s_\tau(H)=\sum_{c=1}^{K}\prod_{\ell=1}^{q}h_{i_\ell c}.
\label{eq:motif-score}
\end{equation}
If the rows of $H$ are one-hot, then $s_\tau(H)=1$ precisely when every node of $\tau$ lies in the same community, and $s_\tau(H)=0$ otherwise. If the rows are soft, $0\le s_\tau(H)\le 1$, so the score is a bounded relaxation; for $q=3$ it becomes triadic co-membership. Viewing $h_{ic}$ as the probability that node $i$ picks community $c$, each product is the probability that all nodes of $\tau$ pick $c$ independently.

The contrastive motif regularizer is
\begin{equation}
\mathcal R_M(H)=
-\!\sum_{\tau\in\mathcal S^{+}}w_\tau^{+}s_\tau(H)
+\eta\!\sum_{\tau\in\mathcal S^{-}}w_\tau^{-}s_\tau(H),
\label{eq:contrastive-motif}
\end{equation}
where $\eta\geq0$ sets the strength of the negative part. Minimizing $\mathcal R_M$ rewards agreement on observed motifs and discourages the same agreement on matched non-instances, instead of pulling every sampled group together. The weights are uniform inside each nonempty set and normalized per set; when the negative set is empty its contribution vanishes.

\subsection{C-MCR-SNMF Objective}

SNMF-style models have long been used for sparse relational data \cite{song2020symmetric,li2022symmetric,luo2023admm,li2023secondorder}. To prevent the motif term from concentrating mass, we penalize departures from the community masses implied by initialization:
\begin{equation}
\mathcal R_B(H)=\frac{1}{2}\left\|H^\top\mathbf1_n-n\pi\right\|_2^2,
\quad
\pi_c=\frac{n_c^{(0)}+\epsilon_\pi}{n+K\epsilon_\pi},
\label{eq:balance}
\end{equation}
in which $\pi=(\pi_1,\ldots,\pi_K)^\top$, $n_c^{(0)}$ is the number of rows whose initial argmax is $c$, and $\epsilon_\pi$ is a pseudocount. The soft mass $\sum_i h_{ic}$ is pulled toward $n\pi_c$, so communities of unequal size are permitted. Only column totals enter the penalty, which means that nodes may swap memberships at no cost as long as the totals stay fixed; consequently, a large $\rho_e$ can lock in a poor initial size estimate.

Combining the four complementary mechanisms gives
\begin{equation}
\min_{H\in\mathcal F}\ J(H)=\frac{1}{4}\left\|A-HH^\top\right\|_F^2
+\frac{\lambda_e}{2}\operatorname{Tr}(H^\top L H)
+\mu_e\mathcal R_M(H)+\rho_e\mathcal R_B(H),
\label{eq:objective}
\end{equation}
with $\lambda_e,\mu_e,\rho_e\geq0$ balancing graph smoothness, motif contrast and size control. Reconstruction and smoothness act on pairs, while $\mathcal R_M$ couples all nodes of a motif at once. For triangles $\mathcal R_M$ is a cubic polynomial with nonzero third-order mixed derivatives, whereas a motif Laplacian is fixed and quadratic. When $\mu_e=0$ the model reduces to a size-controlled graph-regularized SNMF baseline, and replacing $\mathcal M$ changes only the higher-order prior, so the construction is not tied to triangles. Since the positive reward enters with a minus sign, $s_\tau(H)\in[0,1]$, and the weights of a nonempty $\mathcal S^+$ sum to one, $J(H)$ may be negative; with effective weights held fixed it is bounded from below by $-\mu_e$.

\section{Optimization and Algorithm}
\label{sec:opt}

The objective is nonconvex and every iterate has to remain on the row simplexes. The solver therefore starts from a pairwise topology, rescales the coefficients according to initial gradient magnitudes, and runs projected-gradient descent with backtracking. Multiplicative updates do not fit here: the motif gradient changes sign, and renormalizing rows after each update would distort the step. Projected gradient avoids both problems, since it consumes the full gradient, projects exactly onto the simplexes and monitors descent.

\subsection{Gradient Evaluation}

The reconstruction term can be expanded as
\begin{equation}
\frac14\|A-HH^\top\|_F^2=\frac14\operatorname{Tr}(A^\top A)
-\frac12\operatorname{Tr}(H^\top A H)+\frac14\operatorname{Tr}(H^\top H H^\top H).
\label{eq:rec-expansion}
\end{equation}
Since $A=A^\top$, differentiating the last two traces yields $H(H^\top H)-AH$, and the Laplacian term contributes $LH$ in the same way.

For $\sigma\in\{+,-\}$, let the motif message matrix $P^\sigma(H)\in\mathbb R_+^{n\times K}$ be
\begin{equation}
p_{ic}^{\sigma}=\sum_{\substack{\tau\in\mathcal S^{\sigma}\\i\in\tau}}w_\tau^{\sigma}
\prod_{u\in\tau\setminus\{i\}}h_{uc}.
\label{eq:motif-message}
\end{equation}
so that every entry aggregates products of companion memberships. For a triad $(i,j,k)$ the term added to $p_{ic}^{\sigma}$ is $w_{ijk}^{\sigma}h_{jc}h_{kc}$. Collecting the derivatives gives
\begin{align}
\nabla\mathcal R_M(H)&=-P^+(H)+\eta P^-(H),\nonumber\\
\nabla\mathcal R_B(H)&=\mathbf1_n(H^\top\mathbf1_n-n\pi)^\top.
\label{eq:regularizer-gradients}
\end{align}
Combining these expressions with $\nabla\frac14\lVert A-HH^\top\rVert_F^2=H(H^\top H)-AH$ and $\nabla\frac12\operatorname{Tr}(H^\top LH)=LH$ produces the full gradient
\begin{equation}
\nabla J(H)=H(H^\top H)-AH+\lambda_e LH+\mu_e[-P^+(H)+\eta P^-(H)]
+\rho_e\mathbf1_n(H^\top\mathbf1_n-n\pi)^\top.
\label{eq:gradient}
\end{equation}
Three roles are visible in \eqref{eq:gradient}: the first line is pairwise, the second rewards positive instances while penalizing unsupported negative agreement, and the last term spreads the community-mass residual over all nodes. The roles are distinct enough to guide coefficient calibration.

In implementation, message matrices are accumulated instance by instance: for every $i\in\tau$, the product of the remaining $q-1$ rows is added into row $i$ of $P^\sigma$. Motif order is thus respected without building a projection or an $n^q$ tensor.

\subsection{Initialization and Coefficient Calibration}

The warm start approximately solves
\begin{equation}
\min_{H\geq0}\quad
\frac14\|A-HH^\top\|_F^2+\frac12\operatorname{Tr}(H^\top L H).
\label{eq:initialization}
\end{equation}
After flooring at $10^{-12}$ and normalizing each row, the solution gives $H^{(0)}$ and an estimate of $\pi$. To make the terms comparable at the start, we record the Frobenius norms of the unweighted reconstruction, Laplacian, positive-motif and size-control gradients at $H^{(0)}$, written $\gamma_{\rm rec},\gamma_{\rm lap},\gamma_+,\gamma_{\rm bal}$. Given base weights $\lambda,\mu,\rho$, the effective weights are
\begin{equation}
\begin{aligned}[b]
\lambda_e&=\lambda\frac{\max(\gamma_{\rm rec},\epsilon_s)}{\max(\gamma_{\rm lap},\epsilon_s)},\\
\mu_e&=\mu\frac{\max(\gamma_{\rm rec},\epsilon_s)}{\max(\gamma_+,\epsilon_s)},\\
\rho_e&=\rho\frac{\max(\gamma_{\rm rec},\epsilon_s)}{\max(\gamma_{\rm bal},\epsilon_s)}.
\end{aligned}
\label{eq:scaling}
\end{equation}
The floor $\epsilon_s=10^{-12}$ together with clipping of nonzero weights to $[10^{-12},10^{12}]$ prevents extreme rescaling. Cancellation with the negative gradient is avoided by using $P^+$. Within a run the weights remain fixed and backtracking governs every step. Since a different $H^{(0)}$ changes the weights and therefore the solution, and seed variation also perturbs sampling, initialization sensitivity cannot be isolated from sampling effects.

\subsection{Projected-Gradient Learning Rule}

At iteration $t$, write $G^{(t)}=\nabla J(H^{(t)})$. A trial step $\alpha>0$ produces the projected candidate $Y(\alpha)=\Pi_{\mathcal F}(H^{(t)}-\alpha G^{(t)})$, which is accepted when
\begin{align}
Y(\alpha)&=\Pi_{\mathcal F}\!\left(H^{(t)}-\alpha G^{(t)}\right),\nonumber\\
J(Y(\alpha))&\leq J(H^{(t)})+\langle G^{(t)},Y(\alpha)-H^{(t)}\rangle
+\frac{1}{2\alpha}\|Y(\alpha)-H^{(t)}\|_F^2.
\label{eq:backtracking}
\end{align}
Otherwise, $\alpha$ is replaced by $\beta\alpha$ with $0<\beta<1$ and the test is repeated; on acceptance, $H^{(t+1)}=Y(\alpha)$. Because the projection keeps every accepted iterate feasible, its optimality condition bounds the right-hand side of \eqref{eq:backtracking} by $J(H^{(t)})$.

Projection acts on each row separately. Given $z\in\mathbb R^K$, the Euclidean projection onto the unit simplex is
\begin{equation}
[\Pi(z)]_c=\max(z_c-\theta,0),\qquad
\sum_{c=1}^{K}\max(z_c-\theta,0)=1,
\label{eq:simplex-projection}
\end{equation}
with $\theta$ determined by sorting the entries of $z$ \cite{duchi2008}. For an accepted step $\alpha_t$, progress is monitored by $g_t=\|H^{(t+1)}-H^{(t)}\|_F/(\alpha_t\max\{1,\|H^{(t)}\|_F\})$ and $\delta_t=|J(H^{(t+1)})-J(H^{(t)})|/\max\{1,|J(H^{(t)})|\}$, using the tolerances listed in Section~\ref{sec:settings}.

\subsection{Algorithm Design and Complexity Analysis}

Labels are read off as $z_i=\arg\max_c h_{ic}$; when fewer than $K$ groups receive nodes, $K$-means is run on the rows of $H$. Algorithm~\ref{alg:cmcr} collects the steps for triangles.

\begin{algorithm}[htbp]
\caption{C-MCR-SNMF for Community Detection}
\label{alg:cmcr}
\begin{algorithmic}[1]
\REQUIRE adjacency $A$, number of communities $K$, weights $\lambda,\mu,\eta,\rho$, ratio $r_-$, run seed, budget $T$, step factor $\beta$, tolerances.
\ENSURE factor $H$ and node labels $z$.
\STATE Build $D$ and $L=D-A$.
\STATE List closed triples $\mathcal T^+$ with \eqref{eq:triad-sets} to define $\mathcal S^+$.
\STATE Draw distinct negatives for $\mathcal S^-$; skip when $\mu\eta=0$.
\STATE Scale $w^+$ and, if nonempty, $w^-$ to sum to one.
\STATE Solve \eqref{eq:initialization}, normalize rows to get $H^{(0)}$, and form $\pi$ via \eqref{eq:balance}.
\STATE Evaluate initial gradient norms and rescale weights with \eqref{eq:scaling}.
\FOR{$t=0,\ldots,T-1$}
  \STATE Build $P^+(H^{(t)})$ and $P^-(H^{(t)})$ with \eqref{eq:motif-message}.
  \STATE Form $G^{(t)}$ from \eqref{eq:gradient}.
  \STATE Shrink $\alpha$ until \eqref{eq:backtracking} is satisfied.
  \STATE Project each row onto the simplex by \eqref{eq:simplex-projection} to get $H^{(t+1)}$; stop when converged.
\ENDFOR
\STATE Assign $z_i\leftarrow\arg\max_c h_{ic}$; fall back to $K$-means when necessary.
\RETURN $H$ and $z$.
\end{algorithmic}
\end{algorithm}

Write $m=|E|$ and $s=\sum_{\tau\in\mathcal S^+\cup\mathcal S^-}|\tau|$. Enumeration and sorting of triangles is performed once and costs $O(\log n\sum_i d_i^2)$. One optimization iteration needs $O(mK+nK^2+sK+nK\log K)$, not counting the extra cost of repeated backtracking evaluations. Since $s=q(|\mathcal S^+|+|\mathcal S^-|)$ for a fixed motif order $q$, the overhead grows linearly with the number of retained instances, and no extra $n\times n$ motif matrix or high-order membership tensor is required.

\section{Experiments}
\label{sec:exp}

\subsection{General Settings}
\label{sec:settings}

Six undirected networks are used, as listed in Table~\ref{tab:datasets}. All methods receive the same topology and the same $K$ as the reference partition. Attributes are not provided, and reference memberships serve only for evaluation.

Nine detectors are compared: M1 is SymNMF \cite{kuang2012}, M2 is GR-SymNMF \cite{cai2011}, M3 is Motif-Spectral \cite{benson2016}, M4 is MotifLap-SymNMF, M5 is AON-HMLL \cite{chodrow2021}, M6 is MoTAD-SumSVD \cite{yu2024}, M7 is CMV-ND \cite{hu2025}, M8 is DeSE \cite{zhang2025}, and M9 is C-MCR-SNMF. Our Python version of M4 relies on a triangle-induced Laplacian. Since M7 and M8 expect node features, the adapters feed them 64 truncated-SVD coordinates of the symmetrically normalized $A+I$, augmented by $\log(1+d_i)$ and normalized rowwise. M7 clusters the concatenation of node features and differential-hop mean features. M8 keeps a fixed-graph two-layer encoder with a soft structural-entropy cut term as well as edge and size penalties, without attribute-graph learning or hierarchical coarsening.

Partition quality is assessed by normalized mutual information (NMI) \cite{strehl2002}, which quantifies the agreement between predicted and reference partitions, and by clustering accuracy (AC) \cite{cai2011}, the share of nodes assigned correctly after optimal label matching. Both are expressed in percent, and we report mean and sample standard deviation across seeds 0--9. Hyperparameters of M9 are chosen without labels, using Newman--Girvan modularity \cite{newman2006}.

No tuning is applied to the baselines. M1, M2 and M4 run at most 300 multiplicative updates, M2 and M4 with unit regularization. M3 performs spectral clustering on the normalized triangle adjacency, M5 uses unit resolution and triangle weight with at most 30 passes, and M6 is initialized by motif spectra. M8 is trained with Adam for 60 epochs using width 64 and learning rate 0.02. Every $K$-means call uses 20 restarts.

For M9, each motif set is truncated at $C=250{,}000$; surplus positives are subsampled uniformly without replacement. The number of negatives is $\min\{\operatorname{round}(r_-|\mathcal S^+|),C\}$, half of which are sought as wedges, the rest as degree-matched candidates drawn through degree deciles, and any remaining deficit is filled with uniformly drawn non-triangles. We fix $\epsilon_\pi=10^{-3}$, run at most 100 warm-start updates and set $\beta=0.5$. Optimization halts when $g_t<10^{-5}$, when $\delta_t<10^{-7}$ after five or more updates, or after 200 updates.

\begin{table}[htbp]
\caption{Statistics of the benchmark networks.}
\label{tab:datasets}
\centering
\setlength{\tabcolsep}{4pt}
\renewcommand{\arraystretch}{1.05}
\small
\begin{tabular}{clrrc}
\hline
ID & Network & Nodes & Edges & $K$ \\
\hline
D1 & Amazon Photo \cite{shchur2018} & 7,650 & 119,081 & 8 \\
D2 & ACM \cite{wang2019} & 3,025 & 13,128 & 3 \\
D3 & DBLP \cite{yang2012} & 5,000 & 21,179 & 5 \\
D4 & NCAA Football \cite{girvan2002} & 115 & 613 & 12 \\
D5 & Citeseer \cite{yang2016} & 3,327 & 4,552 & 6 \\
D6 & PubMed \cite{yang2016} & 19,717 & 44,324 & 3 \\
\hline
\end{tabular}
\end{table}

\begin{table}[htbp]
\caption{NMI performance (mean $\pm$ sample standard deviation over ten random seeds). All values are percentages; the best and second-best means are shown in bold and underlined, respectively.}
\label{tab:comparison-nmi}
\centering
\setlength{\tabcolsep}{2.1pt}
\renewcommand{\arraystretch}{1.08}
\scriptsize
\begin{tabular}{c*{9}{c}}
\hline
Dataset & M1 & M2 & M3 & M4 & M5 & M6 & M7 & M8 & M9 \\
\hline
D1 & 24.74$\pm$1.01 & 36.88$\pm$1.04 & 43.48$\pm$15.62 & 45.89$\pm$1.66 & \underline{55.67$\pm$0.32} & 34.73$\pm$6.71 & 0.49$\pm$0.04 & 0.44$\pm$0.05 & \textbf{56.36$\pm$2.31} \\
D2 & 2.79$\pm$0.18 & 2.85$\pm$0.00 & 5.02$\pm$7.78 & \underline{13.32$\pm$1.98} & 2.34$\pm$2.79 & 2.06$\pm$1.98 & 1.15$\pm$0.00 & 1.07$\pm$0.06 & \textbf{13.67$\pm$0.81} \\
D3 & 3.89$\pm$0.07 & 4.09$\pm$0.05 & 3.86$\pm$0.19 & 5.50$\pm$3.72 & \underline{14.81$\pm$11.09} & 3.85$\pm$0.38 & 1.07$\pm$0.05 & 0.47$\pm$0.05 & \textbf{28.17$\pm$3.74} \\
D4 & 90.47$\pm$1.68 & \textbf{93.18$\pm$1.23} & 92.42$\pm$0.00 & \underline{92.69$\pm$0.00} & 90.03$\pm$0.00 & 90.23$\pm$0.00 & 92.47$\pm$0.11 & 28.71$\pm$2.31 & 92.42$\pm$0.00 \\
D5 & 8.16$\pm$0.95 & 8.11$\pm$1.26 & 5.91$\pm$0.77 & \underline{8.93$\pm$0.92} & 6.37$\pm$5.51 & 5.69$\pm$0.90 & 1.83$\pm$0.07 & 0.79$\pm$0.08 & \textbf{15.98$\pm$1.85} \\
D6 & 2.03$\pm$0.10 & 3.97$\pm$0.15 & 0.51$\pm$0.09 & 3.44$\pm$1.06 & \underline{15.57$\pm$0.03} & 0.51$\pm$0.08 & 0.45$\pm$0.24 & 0.74$\pm$0.07 & \textbf{21.72$\pm$4.98} \\
\hline
\end{tabular}
\end{table}

\begin{table}[htbp]
\caption{AC performance (mean $\pm$ sample standard deviation over ten random seeds). All values are percentages; the best and second-best means are shown in bold and underlined, respectively.}
\label{tab:comparison-ac}
\centering
\setlength{\tabcolsep}{2.1pt}
\renewcommand{\arraystretch}{1.08}
\scriptsize
\begin{tabular}{c*{9}{c}}
\hline
Dataset & M1 & M2 & M3 & M4 & M5 & M6 & M7 & M8 & M9 \\
\hline
D1 & 35.93$\pm$0.59 & 47.72$\pm$1.94 & 45.53$\pm$9.95 & 50.01$\pm$2.44 & \underline{57.53$\pm$1.80} & 43.05$\pm$7.43 & 25.21$\pm$0.02 & 25.34$\pm$0.02 & \textbf{65.25$\pm$4.17} \\
D2 & 33.87$\pm$0.16 & 33.92$\pm$0.00 & 40.91$\pm$4.91 & \underline{43.09$\pm$2.14} & 38.92$\pm$4.38 & 39.20$\pm$2.12 & 37.55$\pm$0.00 & 36.23$\pm$0.18 & \textbf{43.35$\pm$0.25} \\
D3 & 21.34$\pm$0.11 & 21.57$\pm$0.17 & 24.77$\pm$0.31 & 23.12$\pm$3.18 & \underline{34.42$\pm$9.88} & 24.65$\pm$0.19 & 21.09$\pm$0.04 & 20.45$\pm$0.05 & \textbf{40.08$\pm$3.25} \\
D4 & 88.52$\pm$2.45 & \textbf{92.96$\pm$0.27} & \underline{91.30$\pm$0.00} & 90.43$\pm$0.00 & 86.96$\pm$0.00 & 89.57$\pm$0.00 & 91.13$\pm$0.37 & 27.39$\pm$2.10 & \underline{91.30$\pm$0.00} \\
D5 & 25.06$\pm$0.81 & 24.01$\pm$0.28 & 26.22$\pm$0.51 & 25.31$\pm$0.31 & \underline{28.46$\pm$0.49} & 25.68$\pm$0.61 & 22.73$\pm$0.13 & 20.86$\pm$0.04 & \textbf{36.96$\pm$2.94} \\
D6 & 39.78$\pm$0.04 & 40.90$\pm$0.13 & 42.41$\pm$0.11 & 41.82$\pm$0.76 & \underline{49.60$\pm$0.02} & 42.41$\pm$0.11 & 40.13$\pm$0.29 & 40.43$\pm$0.05 & \textbf{58.60$\pm$7.56} \\
\hline
\end{tabular}
\end{table}

\begin{figure}[htbp]
\centering
\includegraphics[width=\linewidth]{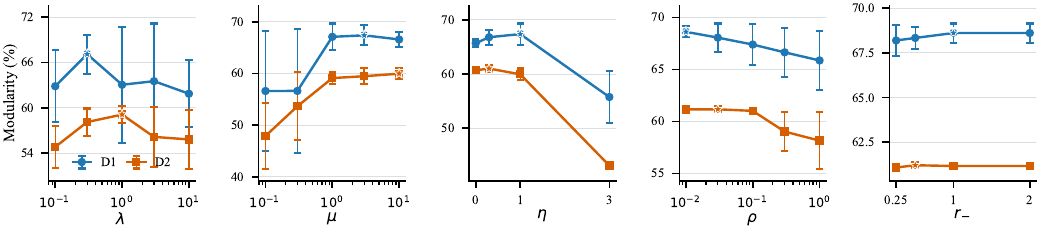}
\caption{Sensitivity of M9 to five hyperparameters on D1 and D2. Curves and error bars denote the mean and standard deviation of modularity over three tuning seeds; stars mark the label-free selected values.}
\label{fig:sensitivity}
\end{figure}

\subsection{Comparison Results and Analysis}

Tables~\ref{tab:comparison-nmi} and \ref{tab:comparison-ac} report the results. M9 attains the best mean NMI and AC on D1, D2, D3, D5 and D6, improving on the strongest baseline by 4.47 NMI and 4.91 AC points on average; the largest margins, 13.36 and 9.00, occur on D3 and D6, respectively. These margins refer to the implementations and tuning budgets examined here.

D4 behaves differently: M2 attains 93.18\% NMI and 92.96\% AC while M9 reaches 92.42\% and 91.30\%. This network is small and its twelve reference groups are nearly balanced, so a plain graph-regularized symmetric baseline is already competitive; the motif contrast appears to pay off mainly when edge structure alone separates communities less cleanly. The ablation below examines each regularizer inside the same model.

\subsection{Parameter Sensitivity}

Fig.~\ref{fig:sensitivity} plots modularity on D1 and D2 as each of the five hyperparameters varies. Tuning proceeds sequentially, one factor at a time, over $\lambda$, $\mu$, $\eta$, $\rho$ and the sampling ratio $r_-$, with candidate sets $\{0.1,0.3,1,3,10\}$, $\{0.1,0.3,1,3,10\}$, $\{0,0.3,1,3\}$, $\{0.01,0.03,0.1,0.3,1\}$ and $\{0.25,0.5,1,2\}$. For each factor we keep the candidate with the largest mean modularity on three tuning seeds; ties are resolved first by smaller deviation and then by the smaller value. Labels play no role in the choice, and the resulting configuration is frozen for all ten benchmark seeds.

The selected values appear in Table~\ref{tab:parameters}. Most curves stay useful over a wide range: D1 prefers moderate motif and negative weights, while D2 prefers a heavier motif weight together with a lower negative ratio.

\begin{table}[htbp]
\caption{Selected hyperparameters of M9.}
\label{tab:parameters}
\centering
\setlength{\tabcolsep}{5pt}
\renewcommand{\arraystretch}{0.95}
\small
\begin{tabular}{c|ccccc}
\hline
Dataset & $\lambda$ & $\mu$ & $\eta$ & $\rho$ & $r_{-}$ \\
\hline
D1 & 0.3 & 3 & 1 & 0.01 & 1 \\
D2 & 1 & 10 & 0.3 & 0.03 & 0.5 \\
D3 & 10 & 0.1 & 0.3 & 1 & 0.5 \\
D4 & 0.1 & 0.1 & 0 & 0.03 & 0.25 \\
D5 & 3 & 1 & 1 & 0.01 & 1 \\
D6 & 10 & 10 & 3 & 0.01 & 2 \\
\hline
\end{tabular}
\end{table}

\subsection{Ablation Analysis}

\begin{figure}[htbp]
\centering
\includegraphics[width=0.82\linewidth]{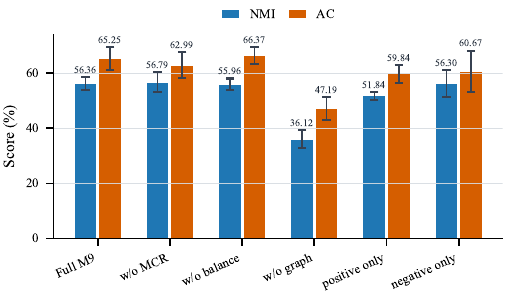}
\caption{Ablation on D1 (mean $\pm$ sample standard deviation over ten seeds).}
\label{fig:ablation}
\end{figure}

The three mechanisms of \eqref{eq:objective} are switched off one at a time: w/o MCR ($\mu=0$), w/o balance ($\rho=0$) and w/o graph ($\lambda=0$). The variants positive only ($\eta=0$) and negative only, which drops positive attraction, separate the two contrastive parts. All remaining base hyperparameters stay at their full-model values and are not retuned. Results on D1 are shown in Fig.~\ref{fig:ablation}.

Without graph regularization, NMI falls from 56.36\% to 36.12\% and AC from 65.25\% to 47.19\%, the sharpest decline among the D1 variants. Both scores also exceed those of positive only (51.84\% NMI, 59.84\% AC) and negative only (56.30\% NMI, 60.67\% AC). Dropping MCR increases NMI to 56.79\% but reduces AC to 62.99\%. Dropping size control gives 55.96\% NMI and 66.37\% AC; since this penalty constrains aggregate community mass, its effect on the two external metrics need not agree.

When only the negative term is removed, both scores drop on D1 but rise slightly on D5, from 15.98\% to 16.10\% NMI and from 36.96\% to 37.22\% AC. Penalizing open wedges heavily may suppress legitimate co-membership when their endpoints do belong to one community. Table~\ref{tab:ablation-cross} reports that dropping MCR raises both scores on D2 and D3 and lowers both on D5 and D6, while dropping size control lowers both on D3. Because the influence of motif contrast varies across networks, the choice of observed motifs and negative samples deserves more careful design so that attraction and repulsion stay balanced.

\begin{table}[htbp]
\caption{Changes in mean NMI and AC after ablation (percentage points relative to the full model).}
\label{tab:ablation-cross}
\centering
\small
\begin{tabular}{c|rr|rr}
\hline
& \multicolumn{2}{c|}{w/o MCR} & \multicolumn{2}{c}{w/o balance} \\
Dataset & $\Delta$NMI & $\Delta$AC & $\Delta$NMI & $\Delta$AC \\
\hline
D1 & $+0.43$ & $-2.26$ & $-0.40$ & $+1.12$ \\
D2 & $+0.38$ & $+0.39$ & $+0.19$ & $+0.05$ \\
D3 & $+1.19$ & $+0.50$ & $-1.45$ & $-0.23$ \\
D4 & 0.00 & 0.00 & 0.00 & 0.00 \\
D5 & $-0.07$ & $-0.16$ & 0.00 & $+0.01$ \\
D6 & $-0.53$ & $-0.42$ & $+0.03$ & $+0.04$ \\
\hline
\end{tabular}
\end{table}

\subsection{Convergence Analysis}

\begin{figure}[!t]
\centering
\includegraphics[width=0.92\linewidth]{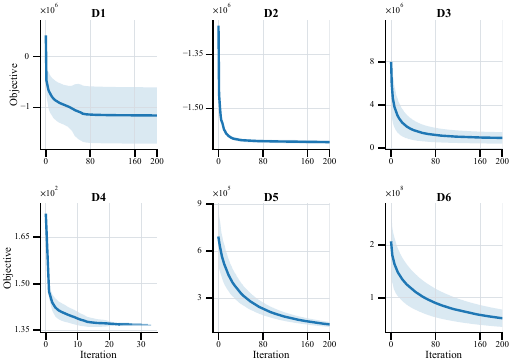}
\caption{Objective trajectories of M9 on D1--D6. Curves and bands denote the mean and sample standard deviation over ten seeds. Iteration 0 denotes initialization. Thin curves on D4 show individual runs after iteration 23.}
\label{fig:convergence}
\end{figure}

Fig.~\ref{fig:convergence} shows monotone descent in all 60 runs: the objective drops quickly at first and then flattens. On D1 the mean objective becomes negative after a single update, and on D2 it is already negative at initialization; in both cases the weighted positive-motif reward dominates the remaining terms of \eqref{eq:objective}.

On D4 the relative objective tolerance is reached after 23--33 updates in all ten runs, while the other 50 runs exhaust the 200-update budget. The projected-gradient criterion never triggers, so stationarity is not certified for the budget-limited runs.

\section{Conclusion and Future Work}
\label{sec:conclusion}

We proposed C-MCR-SNMF, a community detection model that combines graph-regularized SNMF and community-size control with a contrast between observed motifs and matched non-instances. Projected-gradient updates handle signed motif gradients and preserve simplex feasibility. Among the tested methods, the model attains the highest mean NMI and AC on five of six networks, and the ablations show that motif contrast and size control have dataset-dependent effects.

Several directions remain open. First, motif and negative-sample selection should be refined to balance attraction and repulsion, for instance by learning which wedges are genuinely ambiguous. Second, the motif weights can be made topology-dependent, drawing on adaptive feature learning and contrastive regularization developed in other domains \cite{wu2026lightqanet,wu2024lightaware}. Third, scalable motif-message accumulation and accelerated projected-gradient updates, such as momentum or Nesterov-type schemes \cite{li2024snlf,luo2021efficient,luo2022generalize}, deserve further study together with explicit stationarity checks, and the same machinery could be combined with tensor-based multi-way models \cite{wu2022advancing,luo2022neulft} or with graph neural encoders \cite{chen2025enhancing,yuan2025nodecollaboration}.

Beyond citation-like benchmarks, the co-membership contrast is relevant to networked sensing systems, in which relational structure among access points, devices and users drives localization, trajectory prediction and activity recognition. Recent work in that area includes deep Bayesian waypoint estimation \cite{huang2023deepwe}, encoding-based WiFi localization \cite{huang2024wiloc}, spiking neural position regression \cite{huang2025spikepr}, intent-aware transformer activity recognition \cite{huang2026transhar}, hierarchical spiking networks for energy-efficient WiFi localization \cite{huang2026snnloc} and hybrid visual--Kolmogorov--Arnold transformers for pedestrian intention prediction \cite{huang2026vktnet}. Coupling motif-level regularization with such efficient architectures, and validating it on spatio-temporal sensor data, is a natural next step. Visibility-graph representations of time series \cite{mao2023simvgnet,mao2023cikm} offer another higher-order structure to which the contrast could be applied, and extending the analysis to weighted or directed motifs is left for future work.


\begin{thebibliography}{99}
\small
\bibitem{girvan2002}
M. Girvan and M. E. J. Newman, ``Community structure in social and biological networks,'' \emph{Proc. Natl. Acad. Sci. USA}, vol. 99, no. 12, pp. 7821--7826, Jun. 2002.

\bibitem{fortunato2016}
S. Fortunato and D. Hric, ``Community detection in networks: A user guide,'' \emph{Phys. Rep.}, vol. 659, pp. 1--44, Nov. 2016.

\bibitem{jin2023}
D. Jin \emph{et al.}, ``A survey of community detection approaches: From statistical modeling to deep learning,'' \emph{IEEE Trans. Knowl. Data Eng.}, vol. 35, no. 2, pp. 1149--1170, Feb. 2023.

\bibitem{su2024}
X. Su \emph{et al.}, ``A comprehensive survey on community detection with deep learning,'' \emph{IEEE Trans. Neural Netw. Learn. Syst.}, vol. 35, no. 4, pp. 4682--4702, Apr. 2024.

\bibitem{li2024}
J. Li \emph{et al.}, ``A comprehensive review of community detection in graphs,'' \emph{Neurocomputing}, vol. 600, Art. no. 128169, Oct. 2024.

\bibitem{cheng2022a}
D. Cheng, J. Huang, S. Zhang, X. Zhang, and X. Luo, ``A novel approximate spectral clustering algorithm with dense cores and density peaks,'' \emph{IEEE Trans. Syst., Man, Cybern., Syst.}, vol. 52, no. 4, pp. 2348--2360, Apr. 2022.

\bibitem{hu2022a}
L. Hu, X. Pan, Z. Tang, and X. Luo, ``A fast fuzzy clustering algorithm for complex networks via a generalized momentum method,'' \emph{IEEE Trans. Fuzzy Syst.}, vol. 30, no. 9, pp. 3473--3485, Sep. 2022.

\bibitem{hu2023fcanmopso}
L. Hu, Y. Yang, Z. Tang, Y. He, and X. Luo, ``FCAN-MOPSO: An improved fuzzy-based graph clustering algorithm for complex networks with multiobjective particle swarm optimization,'' \emph{IEEE Trans. Fuzzy Syst.}, vol. 31, no. 10, pp. 3470--3484, Oct. 2023.

\bibitem{yang2025linkbased}
Y. Yang, L. Hu, G. Li, D. Li, P. Hu, and X. Luo, ``Link-based attributed graph clustering via approximate generative Bayesian learning,'' \emph{IEEE Trans. Syst., Man, Cybern., Syst.}, vol. 55, no. 8, pp. 5730--5743, Aug. 2025.

\bibitem{hu2020an}
L. Hu, S. Yang, X. Luo, and M. Zhou, ``An algorithm of inductively identifying clusters from attributed graphs,'' \emph{IEEE Trans. Big Data}, early access, Jan. 2020.

\bibitem{zhou2023cryptocurr}
Y. Zhou, X. Luo, and M. Zhou, ``Cryptocurrency transaction network embedding from static and dynamic perspectives: An overview,'' \emph{IEEE/CAA J. Autom. Sinica}, vol. 10, no. 5, pp. 1105--1121, May 2023.

\bibitem{mao2019ts}
S. Mao and F. Xiao, ``Time series forecasting based on complex network analysis,'' \emph{IEEE Access}, vol. 7, pp. 40220--40229, 2019.

\bibitem{mao2019cci}
S. Mao and F. Xiao, ``A novel method for forecasting construction cost index based on complex network,'' \emph{Physica A: Stat. Mech. Appl.}, vol. 527, Art. no. 121306, Aug. 2019.

\bibitem{mao2021ccip}
S. Mao, C. Tseng, J. Shang, Y. Wu, and X. Zeng, ``Construction cost index prediction: A visibility graph network method,'' in \emph{Proc. Int. Joint Conf. Neural Netw. (IJCNN)}, 2021, pp. 1--6.

\bibitem{mao2023simvgnet}
S. Mao and X. Zeng, ``SimVGNets: Similarity-based visibility graph networks for carbon price forecasting,'' \emph{Expert Syst. Appl.}, vol. 230, Art. no. 120647, Nov. 2023.

\bibitem{mao2023avgnets}
S. Mao and X. Zeng, ``AVGNets: Angular visibility graph networks with probability attention for time series forecasting,'' in \emph{Proc. IJCAI Workshop AI for Time Series Analysis (AI4TS)}, 2023.

\bibitem{mao2023cikm}
S. Mao and X. Zeng, ``Learning visibility attention graph representation for time series forecasting,'' in \emph{Proc. 32nd ACM Int. Conf. Inf. Knowl. Manag. (CIKM)}, 2023, pp. 4180--4184.

\bibitem{lee1999}
D. D. Lee and H. S. Seung, ``Learning the parts of objects by non-negative matrix factorization,'' \emph{Nature}, vol. 401, pp. 788--791, Oct. 1999.

\bibitem{ding2005}
C. Ding, X. He, and H. D. Simon, ``On the equivalence of nonnegative matrix factorization and spectral clustering,'' in \emph{Proc. SIAM Int. Conf. Data Min.}, 2005, pp. 606--610.

\bibitem{wang2011}
F. Wang, T. Li, X. Wang, S. Zhu, and C. Ding, ``Community discovery using nonnegative matrix factorization,'' \emph{Data Min. Knowl. Discov.}, vol. 22, pp. 493--521, May 2011.

\bibitem{kuang2012}
D. Kuang, C. Ding, and H. Park, ``Symmetric nonnegative matrix factorization for graph clustering,'' in \emph{Proc. SIAM Int. Conf. Data Min.}, 2012, pp. 106--117.

\bibitem{cai2011}
D. Cai, X. He, J. Han, and T. S. Huang, ``Graph regularized nonnegative matrix factorization for data representation,'' \emph{IEEE Trans. Pattern Anal. Mach. Intell.}, vol. 33, no. 8, pp. 1548--1560, Aug. 2011.

\bibitem{ye2020}
F. Ye \emph{et al.}, ``Homophily preserving community detection,'' \emph{IEEE Trans. Neural Netw. Learn. Syst.}, vol. 31, no. 8, pp. 2903--2915, Aug. 2020.

\bibitem{he2022}
C. He \emph{et al.}, ``A survey of community detection in complex networks using nonnegative matrix factorization,'' \emph{IEEE Trans. Comput. Social Syst.}, vol. 9, no. 2, pp. 440--457, Apr. 2022.

\bibitem{liu2023}
Z. Liu, Y. Yi, and X. Luo, ``A high-order proximity-incorporated nonnegative matrix factorization-based community detector,'' \emph{IEEE Trans. Emerg. Topics Comput. Intell.}, vol. 7, no. 3, pp. 700--714, Jun. 2023.

\bibitem{liu2024}
Z. Liu, X. Luo, and M. Zhou, ``Symmetry and graph bi-regularized non-negative matrix factorization for precise community detection,'' \emph{IEEE Trans. Autom. Sci. Eng.}, vol. 21, no. 2, pp. 1406--1420, Apr. 2024.

\bibitem{hajiveiseh2024}
A. Hajiveiseh, S. A. Seyedi, and F. Akhlaghian Tab, ``Deep asymmetric nonnegative matrix factorization for graph clustering,'' \emph{Pattern Recognit.}, vol. 148, Art. no. 110179, Apr. 2024.

\bibitem{liu2025}
Z. Liu, H. Yan, Y. Zhong, and W. Li, ``A relaxed symmetric non-negative matrix factorization approach for community discovery (extended abstract),'' in \emph{Proc. 34th Int. Joint Conf. Artif. Intell.}, 2025, pp. 10916--10921.

\bibitem{sohrabi2026gr}
H. Sohrabi, S. Esmaeili, and P. Moradi, ``Community detection via graph regularized symmetric nonnegative matrix tri-factorization,'' \emph{J. Supercomput.}, vol. 82, no. 4, Art. no. 198, Feb. 2026.

\bibitem{luo2022snmf}
X. Luo, Z. Liu, L. Jin, Y. Zhou, and M. Zhou, ``Symmetric nonnegative matrix factorization-based community detection models and their convergence analysis,'' \emph{IEEE Trans. Neural Netw. Learn. Syst.}, vol. 33, no. 3, pp. 1203--1215, Mar. 2022.

\bibitem{luo2021highlyaccu}
X. Luo, Z. Liu, M. Shang, J. Lou, and M. Zhou, ``Highly-accurate community detection via pointwise mutual information-incorporated symmetric non-negative matrix factorization,'' \emph{IEEE Trans. Netw. Sci. Eng.}, vol. 8, no. 1, pp. 463--476, Jan. 2021.

\bibitem{liu2022symmetry}
Z. Liu, G. Yuan, and X. Luo, ``Symmetry and nonnegativity-constrained matrix factorization for community detection,'' \emph{IEEE/CAA J. Autom. Sinica}, vol. 9, no. 9, pp. 1691--1693, Sep. 2022.

\bibitem{liu2023constraint}
Z. Liu, X. Luo, Z. Wang, and X. Liu, ``Constraint-induced symmetric nonnegative matrix factorization for accurate community detection,'' \emph{Inf. Fusion}, vol. 89, pp. 588--602, Jan. 2023.

\bibitem{wang2022multiconst}
Q. Wang, X. Liu, T. Shang, Z. Liu, H. Yang, and X. Luo, ``Multi-constrained embedding for accurate community detection on undirected networks,'' \emph{IEEE Trans. Netw. Sci. Eng.}, vol. 9, no. 5, pp. 3675--3690, Sep. 2022.

\bibitem{liu2021convergenc}
Z. Liu, X. Luo, and Z. Wang, ``Convergence analysis of single latent factor-dependent, nonnegative, and multiplicative update-based nonnegative latent factor models,'' \emph{IEEE Trans. Neural Netw. Learn. Syst.}, vol. 32, no. 4, pp. 1737--1749, Apr. 2021.

\bibitem{song2020symmetric}
Y. Song, M. Li, X. Luo, G. Yang, and C. Wang, ``Improved symmetric and nonnegative matrix factorization models for undirected, sparse and large-scaled networks: A triple factorization-based approach,'' \emph{IEEE Trans. Ind. Informat.}, vol. 16, no. 5, pp. 3006--3017, May 2020.

\bibitem{li2022symmetric}
M. Li and Y. Song, ``Triple factorization-like symmetric NLF models with latent item-item relationship,'' \emph{IEEE Trans. Syst., Man, Cybern., Syst.}, vol. 52, no. 10, pp. 6073--6084, Oct. 2022.

\bibitem{li2023secondorder}
W. Li, R. Wang, X. Luo, and M. Zhou, ``A second-order symmetric non-negative latent factor model for undirected weighted network representation,'' \emph{IEEE Trans. Netw. Sci. Eng.}, vol. 10, no. 2, pp. 606--618, Mar./Apr. 2023.

\bibitem{luo2023admm}
X. Luo, Y. Zhong, Z. Wang, and M. Li, ``An alternating-direction-method of multipliers-incorporated approach to symmetric non-negative latent factor analysis,'' \emph{IEEE Trans. Neural Netw. Learn. Syst.}, vol. 34, no. 8, pp. 4826--4840, Aug. 2023.

\bibitem{milo2002}
R. Milo, S. Shen-Orr, S. Itzkovitz, N. Kashtan, D. Chklovskii, and U. Alon, ``Network motifs: Simple building blocks of complex networks,'' \emph{Science}, vol. 298, no. 5594, pp. 824--827, Oct. 2002.

\bibitem{benson2016}
A. R. Benson, D. F. Gleich, and J. Leskovec, ``Higher-order organization of complex networks,'' \emph{Science}, vol. 353, no. 6295, pp. 163--166, Jul. 2016.

\bibitem{zhou2006}
D. Zhou, J. Huang, and B. Sch\"olkopf, ``Learning with hypergraphs: Clustering, classification, and embedding,'' in \emph{Proc. Adv. Neural Inf. Process. Syst.}, vol. 19, 2006, pp. 1601--1608.

\bibitem{chodrow2021}
P. S. Chodrow, N. Veldt, and A. R. Benson, ``Generative hypergraph clustering: From blockmodels to modularity,'' \emph{Sci. Adv.}, vol. 7, no. 28, Art. no. eabh1303, Jul. 2021.

\bibitem{yu2024}
X. Yu and J. Zhu, ``Network community detection using higher-order structures,'' \emph{Biometrika}, vol. 111, no. 3, pp. 903--923, Sep. 2024.

\bibitem{wu2023}
X. Wu, H. Zhang, Y. Quan, Q. Miao, and P. G. Sun, ``Graph embedding based on motif-aware feature propagation for community detection,'' \emph{Physica A: Stat. Mech. Appl.}, vol. 630, Art. no. 129205, Nov. 2023.

\bibitem{xiao2025}
J. Xiao, Y.-C. Zou, and X.-K. Xu, ``Higher-order community detection by motif-based modularity optimization,'' \emph{IEEE Trans. Big Data}, vol. 11, no. 5, pp. 2529--2544, Oct. 2025.

\bibitem{hu2025}
Y. Hu \emph{et al.}, ``Scalable attribute-missing graph clustering via neighborhood differentiation,'' in \emph{Proc. 42nd Int. Conf. Mach. Learn.}, 2025, pp. 71865--71883.

\bibitem{zhang2025}
J. Zhang, H. Peng, L. Sun, G. Wu, C. Liu, and Z. Yu, ``Unsupervised graph clustering with deep structural entropy,'' in \emph{Proc. 31st ACM SIGKDD Conf. Knowl. Discovery Data Mining}, 2025, pp. 3752--3763.

\bibitem{bu2025}
X. Bu, G. Wang, and X. Hou, ``Motif-based mix-order nonnegative matrix factorization for community detection,'' \emph{Physica A: Stat. Mech. Appl.}, vol. 661, Art. no. 130350, Mar. 2025.

\bibitem{sohrabi2026dmra}
H. Sohrabi, S. A. Seyedi, S. Esmaeili, and P. Moradi, ``Community detection via deep motif-regularized asymmetric nonnegative matrix factorization,'' \emph{Eng. Appl. Artif. Intell.}, vol. 165, Art. no. 113505, 2026.

\bibitem{lin2026ncsac}
L. Lin \emph{et al.}, ``NCSAC: Effective neural community search via attribute-augmented conductance,'' \emph{IEEE Trans. Knowl. Data Eng.}, vol. 38, no. 2, pp. 1221--1235, Feb. 2026.

\bibitem{luo2021an}
X. Luo, Z. Wang, and M. Shang, ``An instance-frequency-weighted regularization scheme for non-negative latent factor analysis on high-dimensional and sparse data,'' \emph{IEEE Trans. Syst., Man, Cybern., Syst.}, vol. 51, no. 6, pp. 3522--3532, Jun. 2021.

\bibitem{luo2021nonnegativ}
X. Luo, Y. Yuan, M. Zhou, Z. Liu, and M. Shang, ``Non-negative latent factor model based on $\beta$-divergence for recommender systems,'' \emph{IEEE Trans. Syst., Man, Cybern., Syst.}, vol. 51, no. 8, pp. 4612--4623, Aug. 2021.

\bibitem{luo2021latent}
X. Luo, D. Wang, M. Zhou, and H. Yuan, ``Latent factor-based recommenders relying on extended stochastic gradient descent algorithms,'' \emph{IEEE Trans. Syst., Man, Cybern., Syst.}, vol. 51, no. 2, pp. 916--926, Feb. 2021.

\bibitem{luo2021algorithms}
X. Luo, M. Zhou, S. Li, D. Wu, Z. Liu, and M. Shang, ``Algorithms of unconstrained non-negative latent factor analysis for recommender systems,'' \emph{IEEE Trans. Big Data}, vol. 7, no. 1, pp. 227--240, Mar. 2021.

\bibitem{wu2022an}
D. Wu, M. Shang, X. Luo, and Z. Wang, ``An $\ell_1$- and $\ell_2$-norm-oriented latent factor model for recommender systems,'' \emph{IEEE Trans. Neural Netw. Learn. Syst.}, vol. 33, no. 10, pp. 5775--5788, Oct. 2022.

\bibitem{wu2021robust}
D. Wu and X. Luo, ``Robust latent factor analysis for precise representation of high-dimensional and sparse data,'' \emph{IEEE/CAA J. Autom. Sinica}, vol. 8, no. 4, pp. 796--805, Apr. 2021.

\bibitem{wu2024mmlf}
D. Wu, P. Zhang, Y. He, and X. Luo, ``MMLF: Multi-metric latent feature analysis for high-dimensional and incomplete data,'' \emph{IEEE Trans. Serv. Comput.}, vol. 17, no. 2, pp. 575--588, Mar. 2024.

\bibitem{wu2022a}
D. Wu, Q. He, X. Luo, M. Shang, Y. He, and G. Wang, ``A posterior-neighborhood-regularized latent factor model for highly accurate web service QoS prediction,'' \emph{IEEE Trans. Serv. Comput.}, vol. 15, no. 2, pp. 793--805, Mar. 2022.

\bibitem{wu2020a}
D. Wu, X. Luo, M. Shang, Y. He, G. Wang, and X. Wu, ``A data-characteristic-aware latent factor model for web services QoS prediction,'' \emph{IEEE Trans. Knowl. Data Eng.}, early access, Jan. 2020.

\bibitem{wu2022ax}
D. Wu, Y. He, X. Luo, and M. Zhou, ``A latent factor analysis-based approach to online sparse streaming feature selection,'' \emph{IEEE Trans. Syst., Man, Cybern., Syst.}, vol. 52, no. 11, pp. 6744--6758, Nov. 2022.

\bibitem{wu2021a}
D. Wu, X. Luo, M. Shang, Y. He, G. Wang, and M. Zhou, ``A deep latent factor model for high-dimensional and sparse matrices in recommender systems,'' \emph{IEEE Trans. Syst., Man, Cybern., Syst.}, vol. 51, no. 7, pp. 4285--4296, Jul. 2021.

\bibitem{wu2024a}
D. Wu, X. Luo, Y. He, and M. Zhou, ``A prediction-sampling-based multilayer-structured latent factor model for accurate representation to high-dimensional and sparse data,'' \emph{IEEE Trans. Neural Netw. Learn. Syst.}, vol. 35, no. 3, pp. 3845--3858, Mar. 2024.

\bibitem{wu2023a}
D. Wu, P. Zhang, Y. He, and X. Luo, ``A double-space and double-norm ensembled latent factor model for highly accurate web service QoS prediction,'' \emph{IEEE Trans. Serv. Comput.}, vol. 16, no. 2, pp. 802--814, Mar. 2023.

\bibitem{wu2025an}
D. Wu \emph{et al.}, ``An outlier-resilient autoencoder for representing high-dimensional and incomplete data,'' \emph{IEEE Trans. Emerg. Topics Comput. Intell.}, vol. 9, no. 2, pp. 1379--1391, Apr. 2025.

\bibitem{bi2024a}
F. Bi, T. He, and X. Luo, ``A fast nonnegative autoencoder-based approach to latent feature analysis on high-dimensional and incomplete data,'' \emph{IEEE Trans. Serv. Comput.}, vol. 17, no. 3, pp. 733--746, May 2024.

\bibitem{huang2024a}
T. Huang, C. Liang, D. Wu, and Y. He, ``A debiasing autoencoder for recommender system,'' \emph{IEEE Trans. Consum. Electron.}, vol. 70, no. 1, pp. 3603--3613, Feb. 2024.

\bibitem{wu2023hyperparam}
D. Wu, B. Sun, and M. Shang, ``Hyperparameter learning for deep learning-based recommender systems,'' \emph{IEEE Trans. Serv. Comput.}, vol. 16, no. 4, pp. 2699--2712, Jul. 2023.

\bibitem{wu2023ax}
D. Wu, Y. He, and X. Luo, ``A graph-incorporated latent factor analysis model for high-dimensional and sparse data,'' \emph{IEEE Trans. Emerg. Topics Comput.}, vol. 11, no. 4, pp. 907--917, Oct. 2023.

\bibitem{wu2025robust}
D. Wu, Z. Li, Z. Yu, Y. He, and X. Luo, ``Robust low-rank latent feature analysis for spatiotemporal signal recovery,'' \emph{IEEE Trans. Neural Netw. Learn. Syst.}, vol. 36, no. 2, pp. 2829--2842, Feb. 2025.

\bibitem{luo2020temporal}
X. Luo, H. Wu, H. Yuan, and M. Zhou, ``Temporal pattern-aware QoS prediction via biased non-negative latent factorization of tensors,'' \emph{IEEE Trans. Cybern.}, vol. 50, no. 5, pp. 1798--1809, May 2020.

\bibitem{xu2022a}
X. Xu, D. Wu, and M. Shang, ``A structure-characteristic-aware network embedding model via differential evolution,'' \emph{Expert Syst. Appl.}, vol. 204, Art. no. 117611, Oct. 2022.

\bibitem{luo2022positiontr}
X. Luo, Y. Yuan, S. Chen, N. Zeng, and Z. Wang, ``Position-transitional particle swarm optimization-incorporated latent factor analysis,'' \emph{IEEE Trans. Knowl. Data Eng.}, vol. 34, no. 8, pp. 3958--3970, Aug. 2022.

\bibitem{chen2023a}
J. Chen, R. Wang, D. Wu, and X. Luo, ``A differential evolution-enhanced position-transitional approach to latent factor analysis,'' \emph{IEEE Trans. Emerg. Topics Comput. Intell.}, vol. 7, no. 2, pp. 389--401, Apr. 2023.

\bibitem{luo2024pseudo}
X. Luo, J. Chen, Y. Yuan, and Z. Wang, ``Pseudo gradient-adjusted particle swarm optimization for accurate adaptive latent factor analysis,'' \emph{IEEE Trans. Syst., Man, Cybern., Syst.}, vol. 54, no. 4, pp. 2213--2226, Apr. 2024.

\bibitem{chen2024ax}
J. Chen \emph{et al.}, ``A state-migration particle swarm optimizer for adaptive latent factor analysis of high-dimensional and incomplete data,'' \emph{IEEE/CAA J. Autom. Sinica}, vol. 11, no. 11, pp. 2220--2235, Nov. 2024.

\bibitem{lyu2026dynamic}
C. Lyu, Z. Ma, X. Luo, and Y. Shi, ``Dynamic stochastic reorientation particle swarm optimization for adaptive latent factor analysis in high-dimensional sparse matrices,'' \emph{IEEE Trans. Knowl. Data Eng.}, vol. 38, no. 1, pp. 222--234, Jan. 2026.

\bibitem{li2024a}
J. Li, X. Luo, Y. Yuan, and S. Gao, ``A nonlinear PID-incorporated adaptive stochastic gradient descent algorithm for latent factor analysis,'' \emph{IEEE Trans. Autom. Sci. Eng.}, vol. 21, no. 3, pp. 3742--3756, Jul. 2024.

\bibitem{yuan2024a}
Y. Yuan, J. Li, and X. Luo, ``A fuzzy PID-incorporated stochastic gradient descent algorithm for fast and accurate latent factor analysis,'' \emph{IEEE Trans. Fuzzy Syst.}, vol. 32, no. 7, pp. 4049--4061, Jul. 2024.

\bibitem{li2025learning}
J. Li, Y. Yuan, and X. Luo, ``Learning error refinement in stochastic gradient descent-based latent factor analysis via diversified PID controllers,'' \emph{IEEE Trans. Emerg. Topics Comput. Intell.}, vol. 9, no. 5, pp. 3582--3597, Oct. 2025.

\bibitem{yuan2025a}
Y. Yuan, S. Lu, and X. Luo, ``A proportional integral controller-enhanced non-negative latent factor analysis model,'' \emph{IEEE/CAA J. Autom. Sinica}, vol. 12, no. 6, pp. 1246--1259, Jun. 2025.

\bibitem{li2026adaptivepid}
J. Li, Y. Yuan, T. He, and X. Luo, ``Adaptive PID-incorporated nonnegative latent factor analysis,'' \emph{IEEE Trans. Syst., Man, Cybern., Syst.}, vol. 56, no. 7, pp. 4384--4397, Jul. 2026.

\bibitem{yuan2023a}
Y. Yuan, X. Luo, M. Shang, and Z. Wang, ``A Kalman-filter-incorporated latent factor analysis model for temporally dynamic sparse data,'' \emph{IEEE Trans. Cybern.}, vol. 53, no. 9, pp. 5788--5801, Sep. 2023.

\bibitem{shang2022an}
M. Shang, Y. Yuan, X. Luo, and M. Zhou, ``An $\alpha$--$\beta$-divergence-generalized recommender for highly accurate predictions of missing user preferences,'' \emph{IEEE Trans. Cybern.}, vol. 52, no. 8, pp. 8006--8018, Aug. 2022.

\bibitem{yuan2024adaptive}
Y. Yuan, R. Wang, G. Yuan, and X. Luo, ``Adaptive divergence-based non-negative latent factor analysis of high-dimensional and incomplete matrices from industrial applications,'' \emph{IEEE Trans. Emerg. Topics Comput. Intell.}, vol. 8, no. 2, pp. 1209--1222, Apr. 2024.

\bibitem{lyu2026genetic}
C. Lyu, J. Cheng, X. Luo, and Y. Shi, ``Genetic algorithm-based two-step optimization for precise latent factor analysis,'' \emph{IEEE Trans. Neural Netw. Learn. Syst.}, vol. 37, no. 5, pp. 2294--2306, May 2026.

\bibitem{luo2021efficient}
X. Luo, Q. Wen, A. Dong, K. Sedraoui, and M. Zhou, ``Efficient and high-quality recommendations via momentum-incorporated parallel stochastic gradient descent-based learning,'' \emph{IEEE/CAA J. Autom. Sinica}, vol. 8, no. 2, pp. 402--411, Feb. 2021.

\bibitem{luo2022generalize}
X. Luo, Y. Zhou, Z. Liu, L. Hu, and M. Zhou, ``Generalized Nesterov's acceleration-incorporated, non-negative and adaptive latent factor analysis,'' \emph{IEEE Trans. Serv. Comput.}, vol. 15, no. 5, pp. 2809--2823, Sep. 2022.

\bibitem{qin2024asynchrono}
W. Qin and X. Luo, ``Asynchronous parallel fuzzy stochastic gradient descent for high-dimensional incomplete data representation,'' \emph{IEEE Trans. Fuzzy Syst.}, vol. 32, no. 2, pp. 445--459, Feb. 2024.

\bibitem{luo2023fast}
X. Luo, Y. Zhou, Z. Liu, and M. Zhou, ``Fast and accurate non-negative latent factor analysis of high-dimensional and sparse matrices in recommender systems,'' \emph{IEEE Trans. Knowl. Data Eng.}, vol. 35, no. 4, pp. 3897--3911, Apr. 2023.

\bibitem{yuan2022a}
Y. Yuan, Q. He, X. Luo, and M. Shang, ``A multilayered-and-randomized latent factor model for high-dimensional and sparse matrices,'' \emph{IEEE Trans. Big Data}, vol. 8, no. 3, pp. 784--794, Jun. 2022.

\bibitem{chen2024sdgnn}
J. Chen, Y. Yuan, and X. Luo, ``SDGNN: Symmetry-preserving dual-stream graph neural networks,'' \emph{IEEE/CAA J. Autom. Sinica}, vol. 11, no. 7, pp. 1717--1719, Jul. 2024.

\bibitem{chen2025enhancing}
J. Chen, X. Luo, Y. Yuan, and Z. Wang, ``Enhancing graph convolutional networks with an efficient k-hop neighborhood approach,'' \emph{Inf. Fusion}, vol. 124, Art. no. 103297, Dec. 2025.

\bibitem{wang2025gtat}
L. Wang, K. Liu, and Y. Yuan, ``GT-A$^2$T: Graph tensor alliance attention network,'' \emph{IEEE/CAA J. Autom. Sinica}, vol. 12, no. 10, pp. 2165--2167, Oct. 2025.

\bibitem{wang2026graph}
L. Wang, Y. Yuan, and X. Luo, ``Graph tensor convolutional network,'' \emph{IEEE Trans. Syst., Man, Cybern., Syst.}, vol. 56, no. 5, pp. 3008--3024, May 2026.

\bibitem{wang2026advanced}
L. Wang, Y. Yuan, and X. Luo, ``Advanced high-order graph convolutional networks with assorted time-frequency transforms,'' \emph{IEEE/CAA J. Autom. Sinica}, vol. 13, no. 2, pp. 394--408, Feb. 2026.

\bibitem{lin2026dual}
L. Lin and X. Luo, ``Dual channel graph convolutional networks via personalized PageRank,'' \emph{IEEE/CAA J. Autom. Sinica}, vol. 13, no. 1, pp. 221--223, Jan. 2026.

\bibitem{bi2023twostream}
F. Bi, T. He, Y. Xie, and X. Luo, ``Two-stream graph convolutional network-incorporated latent feature analysis,'' \emph{IEEE Trans. Serv. Comput.}, vol. 16, no. 4, pp. 3027--3042, Jul. 2023.

\bibitem{luo2026spatiotemp}
X. Luo, F. Bi, and T. He, ``Spatiotemporal graph neural network-incorporated latent factorization of tensors for dynamic QoS estimation,'' \emph{IEEE/CAA J. Autom. Sinica}, vol. 13, no. 7, pp. 1642--1656, Jul. 2026.

\bibitem{yuan2025nodecollaboration}
Y. Yuan, Y. Wang, and X. Luo, ``A node-collaboration-informed graph convolutional network for highly accurate representation to undirected weighted graph,'' \emph{IEEE Trans. Neural Netw. Learn. Syst.}, vol. 36, no. 6, pp. 11507--11519, Jun. 2025.

\bibitem{chen2025neighborhood}
J. Chen, Y. Yuan, X. Luo, and X. Gao, ``An adaptive neighborhood-resonated graph convolution network for undirected weighted graph representation,'' \emph{IEEE Trans. Neural Netw. Learn. Syst.}, vol. 36, no. 11, pp. 19939--19950, Nov. 2025.

\bibitem{luo2022a}
X. Luo, H. Wu, Z. Wang, J. Wang, and D. Meng, ``A novel approach to large-scale dynamically weighted directed network representation,'' \emph{IEEE Trans. Pattern Anal. Mach. Intell.}, vol. 44, no. 12, pp. 9756--9773, Dec. 2022.

\bibitem{wu2022advancing}
H. Wu, X. Luo, and M. Zhou, ``Advancing non-negative latent factorization of tensors with diversified regularization schemes,'' \emph{IEEE Trans. Serv. Comput.}, vol. 15, no. 3, pp. 1334--1344, May 2022.

\bibitem{wu2022axx}
H. Wu, X. Luo, M. Zhou, M. J. Rawa, K. Sedraoui, and A. Albeshri, ``A PID-incorporated latent factorization of tensors approach to dynamically weighted directed network analysis,'' \emph{IEEE/CAA J. Autom. Sinica}, vol. 9, no. 3, pp. 533--546, Mar. 2022.

\bibitem{wu2024ax}
H. Wu, Y. Qiao, and X. Luo, ``A fine-grained regularization scheme for non-negative latent factorization of high-dimensional and incomplete tensors,'' \emph{IEEE Trans. Serv. Comput.}, vol. 17, no. 6, pp. 3006--3021, Nov. 2024.

\bibitem{wang2025a}
Q. Wang, H. Wu, and X. Luo, ``A convolution bias-incorporated nonnegative latent factorization of tensors model for accurate representation learning to dynamic directed graphs,'' \emph{IEEE Trans. Syst., Man, Cybern., Syst.}, vol. 55, no. 12, pp. 8902--8914, Dec. 2025.

\bibitem{wu2026temporal}
H. Wu, X. Luo, and X. Gao, ``Temporal relations-aware nonnegative latent factorization of tensors for dynamic directed graph representation,'' \emph{IEEE Trans. Syst., Man, Cybern., Syst.}, vol. 56, no. 9, pp. 5318--5331, Sep. 2026.

\bibitem{wu2026a}
H. Wu, Q. Wang, A. Zeng, and X. Luo, ``A fuzzy Nesterov-accelerated nonnegative latent factorization of tensors model for efficient representation of dynamic directed graph,'' \emph{IEEE Trans. Fuzzy Syst.}, vol. 34, no. 11, pp. 3730--3744, Nov. 2026.

\bibitem{luo2022neulft}
X. Luo, H. Wu, and Z. Li, ``NeuLFT: A novel approach to nonlinear canonical polyadic decomposition on high-dimensional incomplete tensors,'' \emph{IEEE Trans. Knowl. Data Eng.}, early access, Jan. 2022.

\bibitem{tang2025neural}
P. Tang and X. Luo, ``Neural Tucker factorization,'' \emph{IEEE/CAA J. Autom. Sinica}, vol. 12, no. 2, pp. 475--477, Feb. 2025.

\bibitem{tang2025autoencodi}
P. Tang, X. Luo, and J. Woodcock, ``Auto-encoding neural Tucker factorization,'' \emph{IEEE Trans. Knowl. Data Eng.}, vol. 37, no. 10, pp. 5795--5807, Oct. 2025.

\bibitem{tang2024temporal}
P. Tang, T. Ruan, H. Wu, and X. Luo, ``Temporal pattern-aware QoS prediction by biased non-negative Tucker factorization of tensors,'' \emph{Neurocomputing}, vol. 582, Art. no. 127447, May 2024.

\bibitem{wang2025biased}
Q. Wang, X. Liao, and H. Wu, ``Biased block term tensor decomposition for temporal pattern-aware QoS prediction,'' \emph{Int. J. Pattern Recognit. Artif. Intell.}, vol. 39, no. 2, Art. no. 2550001, Feb. 2025.

\bibitem{chen2025an}
J. Chen, Q. Wang, and H. Wu, ``An adaptive PID-guided tensor wheel decomposition model for dynamic weighted network representation,'' \emph{Neurocomputing}, vol. 656, Art. no. 131490, Dec. 2025.

\bibitem{wang2026a}
Q. Wang, H. Wu, and X. Luo, ``A highly accurate approach to dynamic network representation learning based on biased nonnegative tensor ring factorization,'' \emph{IEEE Trans. Netw. Serv. Manag.}, vol. 23, pp. 8839--8852, Jan. 2026.

\bibitem{wu2026latent}
H. Wu, L. Yang, and Z. Zhang, ``Latent factorization of tensors in hyperbolic space for spatiotemporal traffic data imputation,'' \emph{IEEE/CAA J. Autom. Sinica}, vol. 13, no. 8, pp. 1991--1993, Aug. 2026.

\bibitem{liao2025a}
X. Liao, H. Wu, T. He, and X. Luo, ``A proximal-ADMM-incorporated nonnegative latent-factorization-of-tensors model for representing dynamic cryptocurrency transaction network,'' \emph{IEEE Trans. Syst., Man, Cybern., Syst.}, vol. 55, no. 11, pp. 8387--8401, Nov. 2025.

\bibitem{liao2025ax}
X. Liao, H. Wu, and X. Luo, ``A novel tensor causal convolution network model for highly-accurate representation to spatio-temporal data,'' \emph{IEEE Trans. Autom. Sci. Eng.}, vol. 22, pp. 19525--19537, Jan. 2025.

\bibitem{chen2024a}
M. Chen, R. Wang, Y. Qiao, and X. Luo, ``A generalized Nesterov's accelerated gradient-incorporated non-negative latent-factorization-of-tensors model for efficient representation to dynamic QoS data,'' \emph{IEEE Trans. Emerg. Topics Comput. Intell.}, vol. 8, no. 3, pp. 2386--2400, Jun. 2024.

\bibitem{xu2025an}
X. Xu, M. Lin, X. Luo, and Z. Xu, ``An adaptively bias-extended non-negative latent factorization of tensors model for accurately representing the dynamic QoS data,'' \emph{IEEE Trans. Serv. Comput.}, vol. 18, no. 2, pp. 603--617, Mar. 2025.

\bibitem{xu2023hrstlr}
X. Xu, M. Lin, X. Luo, and Z. Xu, ``HRST-LR: A Hessian regularization spatio-temporal low rank algorithm for traffic data imputation,'' \emph{IEEE Trans. Intell. Transp. Syst.}, vol. 24, no. 10, pp. 11001--11017, Oct. 2023.

\bibitem{yang2025latent}
H. Yang, M. Lin, H. Chen, X. Luo, and Z. Xu, ``Latent factor analysis model with temporal regularized constraint for road traffic data imputation,'' \emph{IEEE Trans. Intell. Transp. Syst.}, vol. 26, no. 1, pp. 724--741, Jan. 2025.

\bibitem{lin2025a}
M. Lin, J. Liu, H. Chen, X. Xu, X. Luo, and Z. Xu, ``A 3D convolution-incorporated dimension preserved decomposition model for traffic data prediction,'' \emph{IEEE Trans. Intell. Transp. Syst.}, vol. 26, no. 1, pp. 673--690, Jan. 2025.

\bibitem{duchi2008}
J. Duchi, S. Shalev-Shwartz, Y. Singer, and T. Chandra, ``Efficient projections onto the $\ell_1$-ball for learning in high dimensions,'' in \emph{Proc. 25th Int. Conf. Mach. Learn.}, 2008, pp. 272--279.

\bibitem{strehl2002}
A. Strehl and J. Ghosh, ``Cluster ensembles---A knowledge reuse framework for combining multiple partitions,'' \emph{J. Mach. Learn. Res.}, vol. 3, pp. 583--617, Dec. 2002.

\bibitem{newman2006}
M. E. J. Newman, ``Modularity and community structure in networks,'' \emph{Proc. Natl. Acad. Sci. USA}, vol. 103, no. 23, pp. 8577--8582, Jun. 2006.

\bibitem{shchur2018}
O. Shchur, M. Mumme, A. Bojchevski, and S. G\"unnemann, ``Pitfalls of graph neural network evaluation,'' arXiv:1811.05868, 2018.

\bibitem{wang2019}
C. Wang, S. Pan, R. Hu, G. Long, J. Jiang, and C. Zhang, ``Attributed graph clustering: A deep attentional embedding approach,'' in \emph{Proc. 28th Int. Joint Conf. Artif. Intell.}, 2019, pp. 3670--3676.

\bibitem{yang2012}
J. Yang and J. Leskovec, ``Defining and evaluating network communities based on ground-truth,'' in \emph{Proc. 5th ACM Int. Conf. Web Search Data Min.}, 2012, pp. 117--126.

\bibitem{yang2016}
Z. Yang, W. W. Cohen, and R. Salakhutdinov, ``Revisiting semi-supervised learning with graph embeddings,'' in \emph{Proc. 33rd Int. Conf. Mach. Learn.}, 2016, pp. 40--48.

\bibitem{wu2026lightqanet}
X. Wu, Z. Lai, X. Hou, J. Zhou, Y.-N. Zhang, and L. Shen, ``LightQANet: Quantized and adaptive feature learning for low-light image enhancement,'' \emph{IEEE Trans. Multimedia}, vol. 28, pp. 6137--6151, Jan. 2026.

\bibitem{wu2024lightaware}
X. Wu, Z. Lai, J. Zhou, X. Hou, W. Pedrycz, and L. Shen, ``Light-aware contrastive learning for low-light image enhancement,'' \emph{ACM Trans. Multimedia Comput. Commun. Appl.}, vol. 20, no. 9, pp. 1--24, Sep. 2024.

\bibitem{li2024snlf}
M. Li, Y. Song, D. Ding, and R. Sun, ``Triple factorization-based SNLF representation with improved momentum-incorporated AGD: A knowledge transfer approach,'' \emph{IEEE Trans. Knowl. Data Eng.}, vol. 36, no. 12, pp. 9448--9463, Dec. 2024.

\bibitem{huang2023deepwe}
Z. Huang \emph{et al.}, ``DeepWe: A deep Bayesian active learning waypoint estimator for indoor walkers,'' \emph{IEEE Internet Things J.}, vol. 10, no. 11, pp. 9738--9752, Jun. 2023.

\bibitem{huang2024wiloc}
Z. Huang, M. Valkama, J. Zhang, M. Xu, C. Yin, and M. Guan, ``WiLoc: Encoding-based WiFi indoor localization,'' in \emph{Proc. 14th Int. Conf. Indoor Positioning Indoor Navig. (IPIN)}, 2024, pp. 1--6.

\bibitem{huang2025spikepr}
Z. Huang, Y. Zeng, S. Poslad, and F. Gu, ``SpikePR: Position regression with deep spiking neural network,'' \emph{IEEE Sensors J.}, vol. 25, no. 3, pp. 4350--4359, Feb. 2025.

\bibitem{huang2026transhar}
Z. Huang \emph{et al.}, ``TransHAR: Towards intent-aware transformer-based human activity recognition in intelligent IoT communication systems,'' \emph{IEEE Internet Things J.}, vol. 13, no. 9, pp. 18120--18128, May 2026.

\bibitem{huang2026snnloc}
Z. Huang \emph{et al.}, ``SNNLoc: An intelligent hierarchical spiking neural network for energy-efficient WiFi localization,'' \emph{Comput. J.}, early access, Aug. 2026.

\bibitem{huang2026vktnet}
Z. Huang \emph{et al.}, ``VKTNet: A hybrid visual Kolmogorov--Arnold transformer network for pedestrian intention and trajectory prediction,'' in \emph{Proc. IEEE Int. Conf. Acoust. Speech Signal Process. (ICASSP)}, 2026, pp. 10222--10226.

\end{thebibliography}
\end{document}